\documentclass[aps,prl,twocolumn,superscriptaddress,nofootinbib,floatfix]{revtex4-2}
\usepackage{amsmath,amssymb}
\usepackage{graphicx}
\usepackage{comment}
\graphicspath{{figs/v3/}{figs/}{../paper/}}
\usepackage{bm}
\usepackage[colorlinks=true,linkcolor=black,citecolor=black,urlcolor=black]{hyperref}

\newcommand{\MeV}{\ensuremath{\,\mathrm{MeV}}}
\newcommand{\GeV}{\ensuremath{\,\mathrm{GeV}}}

\begin{document}

\title{A Global Model of Charm}

\author{Christian Farina}
\affiliation{University of Illinois, Urbana-Champaign, IL 61801, USA}

\author{Eric S. Swanson}
\email{swansone@pitt.edu}
\affiliation{University of Pittsburgh, Pittsburgh, PA 15260, USA}

\date{\today}

\begin{abstract}
A constituent quark and gluon model that is founded on the Coulomb-gauge QCD Hamiltonian and informed by long-distance
heavy-quark potentials of lattice QCD and effective string theory is constructed. In its strict nonrelativistic form the
Hamiltonian is expanded to order $mv^4$. The coupling and string tension are fitted to lattice
charmonium, and the charm mass is fitted to experiment. With no further parameters, the model describes triply charmed
baryons and, with one shift per gluonic sector, the available
charmonium hybrid states and the lowest hybrid baryons. The 60 lattice levels of the four sectors are described with a mean
deviation of $30\MeV$. A nonperturbative generalisation with relativistic kinematics and a running coupling gives
$38\MeV$. Thus, for the first time, hybrid hadrons can be described with accuracy comparable to tuned quark models.
\end{abstract}

\maketitle

\paragraph*{\textbf{\emph{Introduction.}}}
Discovering evidence of gluonic degrees of freedom in the strong interaction regime is a longstanding goal of hadronic
physics~\cite{Meyer:2015eta} (for a historical perspective, see Ref.~\cite{Swanson:2026ons}). Lattice computations of
charmonium and hybrid charmonium~\cite{Liu:2012ze,Cheung:2016bym} and of triply charmed baryons~\cite{Padmanath:2013zfa}
now resolve the fine structure of gluonic excitations in mesons and baryons. For heavy quarks the lowest hybrids form four
multiplets that correspond to differing chromomagnetic interpolating operators~\cite{Juge:1999ie,Berwein:2015vca}. These
are $H_1=\{1^{--},(0,1,2)^{-+}\}$, $H_2=\{1^{++},(0,1,2)^{+-}\}$, $H_3=\{0^{++},1^{+-}\}$, and
$H_4=\{2^{++},(1,2,3)^{+-}\}$, where the entries refer to $J^{PC}$ and the first member of each set has quark spin $S=0$.
The pattern of hybrid multiplets for light and heavy quarks suggests that the gluonic portion of these states is dominated
by an effective quasigluon with $J^{PC}_g=1^{+-}$~\cite{Dudek:2011bn}. Coulomb-gauge QCD supplies this degree of freedom in
a natural way. Indeed, a sensible Fock space expansion can be developed by building constituent quasiparticles on top of mean-field quark and gluon vacuum Ans\"atze~\cite{Szczepaniak:2001rg}.

We use this formalism to build a model that describes charmonium ($c\bar c$), hybrid charmonium ($c\bar cg$), the
$\Omega_{ccc}$ spectrum, and triply charmed hybrid baryons ($cccg$). The parameters are determined by charmonium and
the model is applied to the three remaining sectors, with an additive energy for each constituent and, where the
data require it, a correction for the sector. Because of its broad range, we refer to it as an \emph{omnimodel}. The model is
presented at two levels. The first is a strict nonrelativistic (NR) expansion to order $mv^4$, which is
transparent and has three fitted parameters. The second is a nonperturbative generalisation that is meant to incorporate relativistic effects. Further details and applications to gluelumps, glueballs, hybrid static potentials, bottomonium,
strangeonium, and mixed-flavour mesons are given in a companion paper~\cite{Farina:2026prd}.

\paragraph*{\textbf{\emph{The model.}}}
The central quantity of the formalism is the instantaneous non-Abelian Coulomb kernel,
\begin{equation}
K^{ab}(\mathbf x,\mathbf y;\mathbf A)=\langle\mathbf x,a|\,\frac{g}{\nabla\cdot\mathbf D}\,(-\nabla^2)\,
\frac{g}{\nabla\cdot\mathbf D}\,|\mathbf y,b\rangle ,
\label{eq:kernel}
\end{equation}
with $\mathbf D$ the adjoint covariant derivative. This operator couples the colour charge densities of quarks and gluons through
$H_C=\frac12\int\rho^aK^{ab}\rho^b$. Its expectation value in the mean-field vacuum gives the static interaction of any pair
of colour charges, weighted by their colour factor. The Dyson equation for this expectation value couples to the gluon gap
equation. The solution gives a static interaction of the Cornell (Coulomb plus linear) form and a quasigluon dispersion
relation that can be approximated by
\begin{equation}
\omega^2(k)=k^2+m_g^2\,e^{-k/b_g},
\label{eq:omega}
\end{equation}
with $m_g=0.6\GeV$ and $b_g=6\GeV$~\cite{Szczepaniak:2001rg}.

The confining part of the static interaction is not taken from the kernel directly. Zwanziger showed that the Coulomb
potential is an upper bound on the Wilson-loop potential~\cite{Zwanziger:2002sh}, and lattice calculations find a Coulomb
string tension about twice the Wilson-loop value~\cite{Greensite:2003xf,Dawid:2024ldq}. We attribute the difference to
collective gluonic configurations between the colour sources, which the mean-field vacuum omits. We postulate that their
leading effect reduces the string tension to the physical value $b$, and that their subleading effects are the long-range
$1/m$ and $1/m^2$ potentials measured on the lattice~\cite{Koma:2006fw,Koma:2007jq,Koma:2009ws} and given by effective
string theory~\cite{PerezNadal:2008vm}. These implement the ``scalar confinement'' of quark model
lore~\cite{Schnitzer:1975ha,Szczepaniak:1996tk,Swanson:1997wy}, with a vector fraction $\epsilon$ ($\epsilon=0$ is pure
scalar). The lattice gives $\epsilon\approx0.15$--$0.25$, and we set $\epsilon=\frac14$.

Following the form of the Coulomb-gauge Hamiltonian, every pair $ij$ of quarks, antiquarks, and gluons (except for the seagull interaction) is assumed to interact via
\begin{equation}
V_{ij}=-\tfrac34\,\langle\mathbf T_i\cdot\mathbf T_j\rangle\,v_{ij},
\label{eq:pair}
\end{equation}
where $\mathbf T_i$ are the colour generators in the appropriate representation, normalised so that $\langle\mathbf T_1\cdot\mathbf T_2\rangle=-\frac43$ in a
$c\bar c$ singlet. This colour dependence is consistent with Casimir scaling~\cite{Bali:2000un}.

\paragraph*{\textbf{\emph{The nonrelativistic model.}}}
The nonstatic part of the Hamiltonian is organised by a Foldy--Wouthuysen expansion of the Coulomb-gauge
Hamiltonian~\cite{Szczepaniak:1996tk}, which agrees with NRQCD at tree level~\cite{Pineda:2000sz}. The Hamiltonian is
$H=H_0+H_1$. The leading-order part,
\begin{equation}
H_0=\sum_q\frac{\mathbf p_q^2}{2m}+\sum_g\omega(p_g)+\sum_{i<j}V_{ij}^{(0)},
\label{eq:H0}
\end{equation}
contains every term without a power of $1/m$, where $m$ is the constituent charm quark mass. Between quarks
\begin{equation}
v^{(0)}=v_C(r)+br,\qquad v_C(r)=-\frac43\,\alpha_s\,\frac{\mathrm{erf}(\sigma r)}{r},
\label{eq:v0}
\end{equation}
with a constant coupling $\alpha_s$. The gluon is light and is not expanded. Its kinetic energy is $\omega(p_g)$, and the
quark--gluon terms that carry no power of $1/m$, namely the symmetrised Coulomb and linear terms and the
gluon-end parts of the long-range potentials listed below, are included in $H_0$. The smearing of the Coulomb term is
required because the quark--gluon Coulomb strength with the relativistic gluon, $\frac32\alpha_s$, is close to the critical
value $2/\pi$~\cite{Herbst:1976ia}. One width, $\sigma=3\GeV$, is used for every pair, so that a single kernel $v_C$ enters
all one-gluon terms. $H_0$ is diagonalised exactly in large Gaussian bases (the Gaussian expansion
method~\cite{Swanson:1992ec,Hiyama:2003cu}).

$H_1$ contains every term with a power of $1/m$ and is evaluated in first-order perturbation theory, with degenerate and
nearly degenerate levels (within $30\MeV$) diagonalised together. For an equal-mass pair at rest with orbital angular
momentum $\mathbf L$ and spin $\mathbf S$ it is
\begin{align}
H_1&=-\frac{p^4}{4m^3}+\frac{2a}{m}\ln(r\cdot1\GeV)-\frac{b}{6m^2}\,\mathbf L\cdot\frac1r\mathbf L
+\frac{\nabla^2v_C}{4m^2}\nonumber\\
&\quad+\frac{1}{m^2}\Bigl[\frac{3v_C'}{2r}+(4\epsilon-1)\frac{b}{2r}\Bigr]\mathbf L\cdot\mathbf S
+\frac{2\nabla^2v_C}{3m^2}\,\mathbf S_1\cdot\mathbf S_2\nonumber\\
&\quad+\frac{v_C'/r-v_C''}{12m^2}\,S_{12}+\frac{1}{m^2}\,p_iO_{ij}p_j ,
\label{eq:H1}
\end{align}
with $S_{12}$ the tensor operator and $O_{ij}$ the Fourier transform of $\tilde v_C(Q)(\delta_{ij}-\hat Q_i\hat Q_j)$. The
second term is the $1/m$ potential of potential NRQCD~\cite{Brambilla:2000gk}, whose long-distance form $a\ln r$ is seen on
the lattice~\cite{Koma:2007jq}. We use $a=0.451\,b$ from these lattice data. Its short-distance $\alpha_s^2/r^2$ part is
omitted, since a fixed-order $\alpha_s^2$ term is meaningful only with a perturbative coupling. The third term is the
orbital potential of effective string theory~\cite{PerezNadal:2008vm}. The spin--orbit term combines one-gluon exchange
with the long-range Eichten--Feinberg potentials $V_1'=-(1-\epsilon)b$ and $V_2'=\epsilon b$~\cite{Eichten:1980mw}.
Because the spin--spin, tensor, and orbit--orbit terms use the same kernel $v_C$, the Gromes relation~\cite{Gromes:1984ma}
holds exactly.

In extending Eq.~(\ref{eq:H1}) to quark--gluon interactions we assume that the instantaneous and transverse gluon exchanges are as specified by the Coulomb-gauge Hamiltonian. The quasigluon kinetic energy is not expanded because its effective mass is not large with respect to typical momenta.
The transverse terms involve gluon exchange between a
quark and a quasigluon, for which the intermediate states are hybrids. In the interests of tractability, we sum them in the closure approximation with a mean
excitation energy $\bar\Delta$, which gives the propagator $1/\omega(Q)[\omega(Q)+\bar\Delta]$. The energy-weighted sum rule
with the model wave functions gives $\bar\Delta\approx0.3\GeV$~\cite{Farina:2026prd}. Between $\bar\Delta=0.2$ and $0.5\GeV$ the
hybrid-meson levels move by at most $7\MeV$ after the gluon constant is refitted, and the mean deviation is unchanged. The
spread of the $H_1$ multiplet decreases from 121 to $106\MeV$ and that of $H_4$ from 36 to $30\MeV$. With $\bar\Delta=0.5\GeV$
the hybrid-baryon levels move by at most $3\MeV$.
The quark kinetic term also contains $g^2\mathbf A^2/2m$, which gives a contact (seagull) interaction of the quasigluon with each quark.
Finally, the remaining long-range structure of Eq.~(\ref{eq:H1}) (the logarithm, the $L^2$ term, and the scalar-vector mixing) is assumed to carry over to the quark--gluon interaction.

Each hadron mass is
\begin{equation}
M=\sum_q m+E_0+\Delta E_1+\sum_i N_ic_i+\delta_S ,
\label{eq:constants}
\end{equation}
where $E_0$ is an eigenvalue of $H_0$, $\Delta E_1$ its first-order shift, $N_i$ the number of constituents of type $i$,
$c_i$ a constant energy per constituent, and $\delta_S$ a correction for the sector $S$ (this is set to zero unless the data require
it). The quark constant $c_c$ cancels in the lattice mass differences used below. The gluon constant $c_g$ does not. It is
fitted to the hybrid mesons, because the gluon rest energy and its Coulomb self-energy each contribute hundreds of MeV.

\paragraph*{\textbf{\emph{Nonperturbative generalisation.}}}
With an eye to possible application to light quarks we also consider a ``relativised'' version of the model.
The generalisation largely follows long-established constituent quark model notions and diagonalises the full
Hamiltonian with four changes~\cite{Farina:2026prd}. (i) Quarks have the kinetic energy $E=\sqrt{\mathbf p^2+m^2}$, and every
$1/m$ in the $1/m^2$ terms becomes $E^{-1}$ in symmetric order, which keeps the operators bounded from below. (ii) The
coupling runs,
\begin{equation}
\alpha_V(Q^2)=\frac{4\pi}{\beta_0\ln\bigl[(Q^2+M_V^2)/\Lambda^2\bigr]},\qquad \beta_0=9,
\label{eq:alphaV}
\end{equation}
which freezes below $Q\approx M_V$~\cite{Cornwall:1981zr,Swanson:2023prd}. We fix $M_V=0.87\GeV$~\cite{Swanson:2023prd}
and fit $\Lambda$. (iii) The smearing width is that of Godfrey and Isgur~\cite{Godfrey:1985xj} ($3.35\GeV$ for $c\bar c$,
$1.25\GeV$ for quark--gluon pairs), and the transverse terms between quarks use the quasigluon propagator $1/\omega^2(Q)$.
The Gromes relation then holds only approximately~\cite{Farina:2026prd}. (iv) The $1/m$ potential uses $a=b/\pi$ of
effective string theory with Poincar\'e invariance~\cite{PerezNadal:2008vm,Brambilla:2003nt}, and $\ln r$ is replaced by
$\ln\sqrt{r^2+r_0^2}$ with $r_0=0.2\,$fm. Momentum dependence is handled by diagonalising the Laplacian in the Gaussian
basis~\cite{Boudreau:2018acp}. In the following the two versions are called ``NR'' and ``nonpert''.

\paragraph*{\textbf{\emph{Omitted interactions.}}}
The second-order energy shifts from iterating the $O(1/m)$ interactions of Eq.~(\ref{eq:H1}) are neglected (explicit computation reveals shifts of a few MeV). The Coulomb kernel $K^{(2)}$ (the term of second order in $g\mathbf A$ in the expansion of Eq.~(\ref{eq:kernel})), which couples quasigluons to the instantaneous interaction, is neglected~\cite{Szczepaniak:2001rg}. This affects the hybrid spectrum and is estimated to cause shifts of order 10 MeV\cite{Farina:2026prd}. Finally, all Fock-sector mixing effects except those due to one-quasigluon exchange are neglected.

\paragraph*{\textbf{\emph{Charmonium.}}}
We compare with the Hadron Spectrum Collaboration calculations of charmonium mesons~\cite{Liu:2012ze} and all-charm
baryons~\cite{Padmanath:2013zfa} made at $m_\pi\approx400\MeV$, so that all four sectors can be compared on equal footing.
Following the lattice conventions, masses are quoted as $M-M_{\eta_c}+2984\MeV$ for mesons and
$M-\frac32M_{\eta_c}+\frac32\cdot2984\MeV$ for baryons, with the model $\eta_c$ mass. The charm mass is fixed by a fit to
the 11 experimental charmonium states below open charm, which needs absolute masses. The NR model describes these states
with a mean deviation of $10.1\MeV$, against $9.5\MeV$ for the model of Barnes, Godfrey, and Swanson refitted to the same
states~\cite{Barnes:2005pb}.

\begin{figure}[t]
\includegraphics[width=\columnwidth]{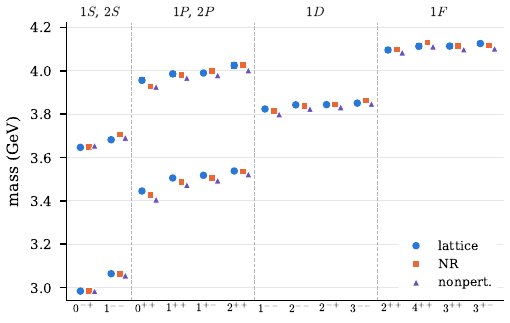}
\caption{Charmonium: lattice~\cite{Liu:2012ze} (circles), the NR model (squares), and the nonpert model (triangles),
relative to the model $\eta_c$ (Table~\ref{tab:params}).}
\label{fig:cc}
\end{figure}

The remaining parameters are fitted to the 20 lattice charmonium levels from $1S$ to $1F$ (Table~\ref{tab:params} and
Fig.~\ref{fig:cc}). The NR model describes them with a mean deviation of $8.8\MeV$. Its largest residuals are $2\,^3P_0$
($-28\MeV$), $2\,^3S_1$ ($+24\MeV$), and $1\,^3P_{0,1}$ ($-18\MeV$), and its hyperfine splitting is $79\MeV$ (lattice
$80\MeV$). The nonpert model gives a mean deviation of $16.3\MeV$ and a hyperfine splitting of $72\MeV$. Its largest
residuals are in the $P$ waves, $1\,^3P_0$ ($-39\MeV$) and $1\,^3P_1$ ($-32\MeV$).

\begin{table}[tb]
\caption{Parameters fitted to the 20 lattice charmonium levels of Ref.~\cite{Liu:2012ze} ($\alpha_s$ or $\Lambda$, and
$b$), with $m_c$ from the fit to experiment and $\epsilon=\frac14$. The NR model has $\sigma=3\GeV$ and the nonpert model
$M_V=0.87\GeV$. The last column is the mean $|{\rm model}-{\rm lattice}|$ relative to the model $\eta_c$.}
\label{tab:params}
\begin{ruledtabular}
\begin{tabular}{lcccc}
model & Coulomb & $b$ (GeV$^2$) & $m_c$ (GeV) & dev. (MeV) \\
\hline
NR & $\alpha_s=0.317$ & 0.209 & 1.368 & 8.8 \\
nonpert & $\Lambda=277\MeV$ & 0.204 & 1.822 & 16.3 \\
\end{tabular}
\end{ruledtabular}
\end{table}

\begin{figure}[t]
\includegraphics[width=\columnwidth]{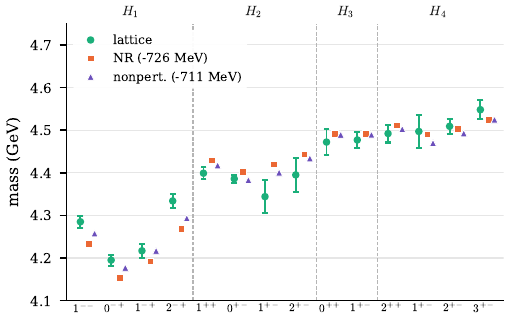}
\caption{Charmonium hybrids $H_1$--$H_4$: lattice~\cite{Liu:2012ze} and the two models, with the gluon constants $c_g$ in
the legend.}
\label{fig:ccg}
\end{figure}

\paragraph*{\textbf{\emph{Hybrid mesons.}}}
The same Hamiltonian, with the appropriate colour factors, gives the four hybrid multiplets of Fig.~\ref{fig:ccg}. In the NR
model the gluon constant is $c_g=-726\MeV$, and the fourteen levels are reproduced with a mean deviation of $32\MeV$. The
$H_1$ ordering $0^{-+}<1^{-+}<1^{--}<2^{-+}$ is reproduced, with a spread of 116 against $139\MeV$. The spread of $H_4$ is
33 against $56\MeV$. The largest deviations are $H_2(1^{+-})$ ($+75\MeV$), $H_1(2^{-+})$ ($-66\MeV$), and $H_1(1^{--})$
($-53\MeV$). The nonpert model, with $c_g=-711\MeV$, has the same $H_1$ spread, an $H_4$ spread of $55\MeV$, and a mean
deviation of $22\MeV$.

A novel feature of the spin structure of hybrids is that it begins at order $1/m_c$, in contrast to the familiar order
$1/m_c^2$ in charmonium, as is also seen in potential NRQCD~\cite{Brambilla:2018pyn}. The effective scalar component is
important here as well. With purely vector confinement in the quark--gluon pairs, the mean deviation of the nonpert model
rises from 22 to $79\MeV$ and the $H_1$ spread from 116 to about $280\MeV$.

\begin{figure}[t]
\includegraphics[width=\columnwidth]{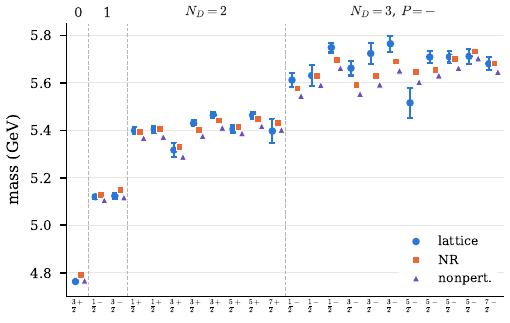}
\caption{$\Omega_{ccc}$: lattice~\cite{Padmanath:2013zfa} and the two models (no baryon input, $\delta_{ccc}=0$), grouped
by the bands $N_D=0$--$3$.}
\label{fig:ccc}
\end{figure}

\paragraph*{\textbf{\emph{Triply charmed baryons.}}}
For $\Omega_{ccc}$ no parameter is changed, $c_c$ cancels, and $\delta_{ccc}=0$, so the full spectrum is a prediction.
Figure~\ref{fig:ccc} compares the models with the 22 lattice levels of Ref.~\cite{Padmanath:2013zfa}, grouped by the number
of derivatives $N_D$ in the interpolating operators, which is the analogue of the quark-model shell. The NR model describes
the $N_D\le2$ bands with a mean deviation of $17\MeV$. Its ground state is $28\MeV$ high, and the $N_D=1$ levels
$\frac12^-$ and $\frac32^-$ are 7 and $24\MeV$ high. The mean offset of these eleven levels is $+5\MeV$, so the data do not
require $\delta_{ccc}$. The $N_D=3$ band lies on average $22\MeV$ low, with a mean deviation of $49\MeV$. The masses of such
highly excited states are difficult to extract on the lattice (as seen in lattice bottomonium~\cite{Farina:2026prd}). The
nonpert model gives mean deviations of 27 and $73\MeV$ for the two groups, with offsets of $-25$ and $-57\MeV$. In the
relativized quark model, by contrast, the baryon constant differs by $-105\MeV$ from the sum of quark constants fixed by the
mesons~\cite{Capstick:1986ter}.

\begin{figure}[t]
\includegraphics[width=\columnwidth]{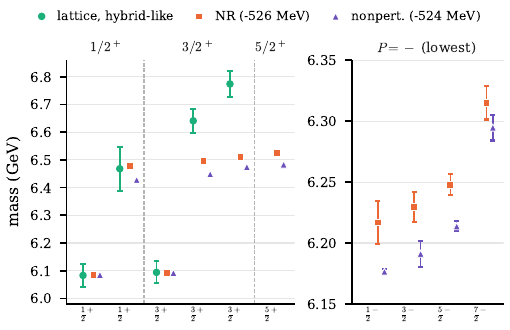}
\caption{Hybrid-like $cccg$ levels: lattice~\cite{Padmanath:2013zfa} (positive parity, strong overlap onto hybrid
operators) and the two models, with $c_g+\delta_{cccg}$ fixed by the lowest $\frac12^+$, $\frac32^+$ pair. The lowest
$\frac52^+$ level and the negative-parity levels (right, expanded scale) are predictions. The error bars on the
negative-parity levels give the numerical uncertainty from the radial basis. We suspect numerical artefacts in the lattice excited $\frac32^+$ states.}
\label{fig:cccg}
\end{figure}

\paragraph*{\textbf{\emph{Hybrid baryons.}}}
In $cccg$ the three quarks form a colour octet. A symmetric $S$-wave core then requires quark spin $\frac12$, and with the
$1^{+-}$ gluon the lowest states are a degenerate pair,
\begin{equation}
(c^3)_{S=\frac12,\,L=0,\,\mathbf 8}\otimes g_{1^{+-}}\;\Rightarrow\;J^P=\tfrac12^+,\ \tfrac32^+ .
\label{eq:hbqn}
\end{equation}
As Fig.~\ref{fig:cccg} shows, this prediction is confirmed by the lattice. The colour factors average
$\langle\mathbf T_i\cdot\mathbf T_j\rangle=-\frac16$ for each $qq$ pair, against $-\frac23$ in $\Omega_{ccc}$, and $-1$ for
each quark--gluon pair, against $-\frac32$ in $c\bar cg$. The quarks are therefore weakly bound to each other and bound to
the gluon with two-thirds of the hybrid-meson strength. In the NR model the rms $cc$ separation in the lowest pair is
$0.58\,$fm, against $0.50\,$fm in the $\Omega_{ccc}$ ground state.

The $cccg$ levels are computed in enlarged radial bases. Convergence was difficult to obtain for excited $J^P=\frac{5}{2}^+$ and negative
parity states. With the gluon constant of the hybrid mesons the
lowest pair lies $199\MeV$ below the lattice. This fixes the sector correction $\delta_{cccg}=+199\MeV$
($c_g+\delta_{cccg}=-526\MeV$). The pair is split by $7\MeV$ (lattice $11\pm58\MeV$). The excited $\frac12^+$ level lies
$10\MeV$ above the lattice, and the two excited $\frac32^+$ levels lie 145 and $264\MeV$ below. In the model these have an $L=0$ $ccc$ core, symmetric with quark spin $\frac12$ or of mixed symmetry with quark spin $\frac32$. As in $\Omega_{ccc}$, these
lattice levels lie high in the spectrum. The nonpert model gives the same pattern, with $\delta_{cccg}=+187\MeV$, a split of
$7\MeV$, and deviations of $-40$, $-192$, and $-300\MeV$. Reference~\cite{Padmanath:2013zfa} does not report
negative-parity hybrids, so the negative-parity levels in the figure are predictions. Those of the NR model lie 20 to
$40\MeV$ above those of the nonpert model. Their numerical uncertainty is up to $17\MeV$, shown by the error bars in
Fig.~\ref{fig:cccg}, and comes from the remaining dependence on the radial basis.

\paragraph*{\textbf{\emph{Discussion.}}}
Table~\ref{tab:summary} summarises the results. One Hamiltonian, calibrated on charmonium, describes the 60 lattice levels
of the four charm sectors with a mean deviation of $30\MeV$ in the NR model and $38\MeV$ in the nonpert model, using two
additive constants ($c_g$ and $\delta_{cccg}$). Without the hybrid baryons, the 56 levels are described with mean
deviations of 24 and $31\MeV$ using $c_g$ alone. The NR model is more accurate in charmonium and $\Omega_{ccc}$, and the
nonpert model in the hybrid mesons. The two agree on the multiplet structure of the hybrids and on the hybrid baryon
pattern, so these features do not depend on the treatment of relativity or of the running coupling.

The gluonic excitation energy is nearly the same in mesons and baryons. On the lattice the spin-averaged $H_1$ lies
$1237(9)\MeV$ above the $1S$ charmonium mean, and the lowest hybrid-baryon pair lies $1325(30)\MeV$ above $\Omega_{ccc}$.
Before the gluon constant is added the NR model finds 1913 and $1824\MeV$, and the nonpert model 1928 and $1845\MeV$. The
excesses of about 680 and $510\MeV$ are absorbed by $c_g$ and $c_g+\delta_{cccg}$ and are not explained. The quark constant
carries from mesons to baryons, since $\delta_{ccc}=0$, but the gluon constant does not, and $\delta_{cccg}$ measures this
failure.

The hybrid baryons are the least constrained sector, and the colour-octet quark core and the terms that involve the gluon
spin and orbital motion may need further development. The remaining deviations of 20--$40\MeV$ are of the size expected
from coupling to open-charm channels and from radiative corrections, which lie outside a potential description. We remark that the degeneracy of the ground state $\frac12^+$ and $\frac32^+$ states is expected to recur in the excited states. In particular, our nearly degenerate excited $\frac12^+$, $\frac32^+$, and $\frac52^+$ levels follows from Fermi
statistics and heavy-quark spin symmetry. The color-octet $ccc$ core has mixed permutation symmetry, so
the symmetric spatial ground state permits only quark spin $S=\frac12$, which with the $1^{+-}$ gluon gives the
$\frac12^+$, $\frac32^+$ ground pair, while the lowest mixed-symmetry $L=0$ excitation permits both
$S=\frac32$ ($\frac12^+$, $\frac32^+$, $\frac52^+$) and $S=\frac12$ ($\frac12^+$, $\frac32^+$).
The splittings within each spin multiplet are suppressed by $1/m_c$, and the two multiplets are separated
by only a few MeV in both models. We conclude that the excited lattice $\frac32^+$ states likely suffer from contamination and should lie much closer to 6500 MeV as predicted here.

The predicted hybrid spectra, in particular the negative-parity hybrid baryons, offer a test of the model that is accessible
to lattice field theory. The model may also guide experimental searches for hybrid hadrons, which have been sought for so
long.

\begin{table}[tb]
\caption{Summary by sector ($m_\pi\approx391$--$400\MeV$): number of lattice levels compared, the additive constant of
Eq.~(\ref{eq:constants}) (MeV), and the mean $|{\rm model}-{\rm lattice}|$ (MeV) for the NR and nonpert models. For
$cccg$ the constant fixes the mean of the lowest pair, so one of the two is counted, with the three excited levels.}
\label{tab:summary}
\begin{ruledtabular}
\begin{tabular}{lccccc}
 & & \multicolumn{2}{c}{NR} & \multicolumn{2}{c}{nonpert} \\
sector & levels & constant & dev. & constant & dev. \\
\hline
$c\bar c$ & 20 & --- & 8.8 & --- & 16.3 \\
$c\bar cg$ & 14 & $-726$ & 31.9 & $-711$ & 22.1 \\
$ccc$, $N_D\le2$ & 11 & --- & 17.1 & --- & 26.7 \\
$ccc$, $N_D=3$ & 11 & --- & 49 & --- & 73 \\
$cccg$ & 4 & $-526$ & 106 & $-524$ & 133 \\
\hline
all & 60 & & 30 & & 38 \\
without $cccg$ & 56 & & 24 & & 31 \\
\end{tabular}
\end{ruledtabular}
\end{table}

\paragraph*{\textbf{\emph{AI Statement.}}} Claude Opus 5.5 was used to generate the diagonalisation code. The spectra were 
independently checked by the authors and ChatGPT(GPT-6.2). Claude was also used for grammar and spell checking, figure preparation, confirming colour algebra, and
orchestrating many fit runs.

\begin{acknowledgments}
ES acknowledges support from the U.S.\ Department of Energy under Grant No.\ DE-SC0019232. This work contributes to the
goals of the US DOE ExoHad Topical Collaboration, Contract No. DE-SC0023598.
\end{acknowledgments}

\bibliography{omniLetterRefs}

@article{Barnes:2005pb,
  author  = {Barnes, T. and Godfrey, S. and Swanson, E. S.},
  title   = {Higher charmonia},
  journal = {Phys. Rev. D},
  volume  = {72},
  pages   = {054026},
  year    = {2005},
  eprint  = {hep-ph/0505002},
  archivePrefix = {arXiv}
}

@article{Berwein:2015vca,
    author = "Berwein, Matthias and Brambilla, Nora and Tarr{\'u}s Castell{\`a}, Jaume and Vairo, Antonio",
    title = "{Quarkonium Hybrids with Nonrelativistic Effective Field Theories}",
    eprint = "1510.04299",
    archivePrefix = "arXiv",
    doi = "10.1103/PhysRevD.92.114019",
    journal = "Phys. Rev. D",
    volume = "92",
    number = "11",
    pages = "114019",
    year = "2015"
}

@article{Brambilla:2000gk,
  author  = {Brambilla, N. and Pineda, A. and Soto, J. and Vairo, A.},
  title   = {The {QCD} potential at {$O(1/m)$}},
  journal = {Phys. Rev. D},
  volume  = {63},
  pages   = {014023},
  year    = {2001},
  eprint  = {hep-ph/0002250},
  archivePrefix = {arXiv}
}

@article{Brambilla:2018pyn,
  author  = {Brambilla, N. and Lai, W. K. and Segovia, J. and Tarr{\'u}s Castell{\`a}, J. and Vairo, A.},
  title   = {Spin structure of heavy-quark hybrids},
  journal = {Phys. Rev. D},
  volume  = {99},
  pages   = {014017},
  year    = {2019},
  eprint  = {1805.07713},
  archivePrefix = {arXiv}
}

@article{Cheung:2016bym,
  author  = {Cheung, G. K. C. and O'Hara, C. and Moir, G. and Peardon, M. and Ryan, S. M. and Thomas, C. E. and Tims, D.},
  collaboration = {Hadron Spectrum},
  title   = {Excited and exotic charmonium, ${D}_s$ and ${D}$ meson spectra for two light quark masses from lattice {QCD}},
  journal = {JHEP},
  volume  = {12},
  pages   = {089},
  year    = {2016},
  eprint  = {1610.01073},
  archivePrefix = {arXiv}
}

@article{Dawid:2024ldq,
  author  = {Dawid, S. M. and Smith, W. A. and Rodas, A. and Perry, R. J. and Fern{\'a}ndez-Ram{\'\i}rez, C. and Swanson, E. S. and Szczepaniak, A. P.},
  title   = {Coulomb confinement in the {Hamiltonian} limit},
  journal = {Phys. Rev. D},
  volume  = {110},
  number  = {9},
  pages   = {094509},
  year    = {2024},
  doi     = {10.1103/PhysRevD.110.094509},
  eprint  = {2408.09007}
}

@article{Dudek:2011bn,
  author  = {Dudek, J. J.},
  title   = {The lightest hybrid meson supermultiplet in {QCD}},
  journal = {Phys. Rev. D},
  volume  = {84},
  pages   = {074023},
  year    = {2011},
  eprint  = {1106.5515},
  archivePrefix = {arXiv}
}

@unpublished{Farina:2026prd,
    author = "Farina, Christian and Swanson, Eric S.",
    title = "{A global model of quarks and glue}",
    note = "companion paper, in preparation",
    year = "2026"
}

@article{Greensite:2003xf,
  author  = {Greensite, J. and Olejnik, S.},
  title   = {Coulomb energy, vortices, and confinement},
  journal = {Phys. Rev. D},
  volume  = {67},
  pages   = {094503},
  year    = {2003},
  eprint  = {hep-lat/0302018}
}

@article{Gromes:1984ma,
  author  = {Gromes, D.},
  journal = {Z. Phys. C},
  volume  = {26},
  pages   = {401},
  year    = {1984}
}

@article{Juge:1999ie,
    author = "Juge, K. J. and Kuti, J. and Morningstar, C. J.",
    title = "{Ab initio study of hybrid $\bar{b}gb$ mesons}",
    eprint = "hep-ph/9902336",
    archivePrefix = "arXiv",
    doi = "10.1103/PhysRevLett.82.4400",
    journal = "Phys. Rev. Lett.",
    volume = "82",
    pages = "4400--4403",
    year = "1999"
}

@article{Koma:2006fw,
  author  = {Koma, Y. and Koma, M.},
  title   = {Spin-dependent potentials from lattice {QCD}},
  journal = {Nucl. Phys. B},
  volume  = {769},
  pages   = {79},
  year    = {2007},
  eprint  = {hep-lat/0609078},
  archivePrefix = {arXiv}
}

@article{Koma:2007jq,
    author = "Koma, Yoshiaki and Koma, Miho and Wittig, Hartmut",
    editor = "Bali, Gunnar and Braun, Vladimir and Gattringer, Christof and Gockeler, Meinulf and Schafer, Andreas and Weisz, Peter and Wettig, Tilo",
    title = "{Relativistic corrections to the static potential at {$O(1/m)$} and {$O(1/m^2)$}}",
    eprint = "0711.2322",
    archivePrefix = "arXiv",
    primaryClass = "hep-lat",
    reportNumber = "MKPH-T-07-15",
    doi = "10.22323/1.042.0111",
    journal = "PoS",
    volume = "LATTICE2007",
    pages = "111",
    year = "2007"
}

@article{Koma:2009ws,
    author = "Koma, Yoshiaki and Koma, Miho",
    editor = "Liu, Chuan and Zhu, Yu",
    title = "{Scaling study of the relativistic corrections to the static potential}",
    eprint = "0911.3204",
    archivePrefix = "arXiv",
    primaryClass = "hep-lat",
    doi = "10.22323/1.091.0122",
    journal = "PoS",
    volume = "LAT2009",
    pages = "122",
    year = "2009"
}

@article{Liu:2012ze,
  author  = {Liu, L. and Moir, G. and Peardon, M. and Ryan, S. M. and Thomas, C. E. and Vilaseca, P. and Dudek, J. J. and Edwards, R. G. and Joo, B. and Richards, D. G.},
  collaboration = {Hadron Spectrum},
  title   = {Excited and exotic charmonium spectroscopy from lattice {QCD}},
  journal = {JHEP},
  volume  = {07},
  pages   = {126},
  year    = {2012},
  eprint  = {1204.5425},
  archivePrefix = {arXiv}
}

@article{Padmanath:2013zfa,
  author  = {Padmanath, M. and Edwards, R. G. and Mathur, N. and Peardon, M.},
  title   = {Spectroscopy of triply-charmed baryons from lattice {QCD}},
  journal = {Phys. Rev. D},
  volume  = {90},
  pages   = {074504},
  year    = {2014},
  eprint  = {1307.7022},
  archivePrefix = {arXiv}
}

@article{PerezNadal:2008vm,
  author  = {P\'erez-Nadal, G. and Soto, J.},
  title   = {Effective string theory constraints on the long distance behavior of the subleading potentials},
  journal = {Phys. Rev. D},
  volume  = {79},
  pages   = {114002},
  year    = {2009},
  eprint  = {0811.2762},
  archivePrefix = {arXiv}
}

@article{Pineda:2000sz,
  author  = {Pineda, A. and Vairo, A.},
  title   = {The {QCD} potential at {$O(1/m^2)$}: complete spin-dependent and spin-independent result},
  journal = {Phys. Rev. D},
  volume  = {63},
  pages   = {054007},
  year    = {2001},
  eprint  = {hep-ph/0009145},
  archivePrefix = {arXiv}
}

@article{Swanson:1997wy,
    author = "Swanson, E. S.",
    editor = "Boffi, S. and Ciofi degli Atti, Claudio and Giannini, M.",
    title = "{Hybrids and quark confinement}",
    eprint = "hep-ph/9706468",
    archivePrefix = "arXiv",
    doi = "10.1016/S0920-5632(97)01080-3",
    journal = "Nucl. Phys. B Proc. Suppl.",
    volume = "64",
    pages = "312--315",
    year = "1998"
}

@article{Szczepaniak:1996tk,
  author  = {Szczepaniak, A. P. and Swanson, E. S.},
  journal = {Phys. Rev. D},
  volume  = {55},
  pages   = {3987},
  year    = {1997},
  eprint  = {hep-ph/9611310},
  archivePrefix = {arXiv}
}

@article{Szczepaniak:2001rg,
  author  = {Szczepaniak, A. P. and Swanson, E. S.},
  title   = {Coulomb gauge {QCD}, confinement, and the constituent representation},
  journal = {Phys. Rev. D},
  volume  = {65},
  pages   = {025012},
  year    = {2001},
  eprint  = {hep-ph/0107078},
  archivePrefix = {arXiv}
}

@article{Zwanziger:2002sh,
  author  = {Zwanziger, D.},
  title   = {No confinement without {Coulomb} confinement},
  journal = {Phys. Rev. Lett.},
  volume  = {90},
  pages   = {102001},
  year    = {2003},
  eprint  = {hep-lat/0209105},
  archivePrefix = {arXiv}
}

@article{Swanson:2026ons,
    author = "Swanson, Eric S.",
    title = "{Hybrid Hadrons: Origins and Development}",
    journal = "",
    eprint = "2611.05817",
    archivePrefix = "arXiv",
    primaryClass = "hep-ph",
    month = nov,
    year = "2026"
}

@article{Meyer:2015eta,
  author  = {Meyer, C. A. and Swanson, E. S.},
  title   = {Hybrid mesons},
  journal = {Prog. Part. Nucl. Phys.},
  volume  = {82},
  pages   = {21},
  year    = {2015},
  eprint  = {1502.07276},
  archivePrefix = {arXiv}
}

@article{Eichten:1980mw,
  author  = {Eichten, E. and Feinberg, F.},
  title   = {Spin dependent forces in {QCD}},
  journal = {Phys. Rev. D},
  volume  = {23},
  pages   = {2724},
  year    = {1981}
}

@article{Schnitzer:1975ha,
  author  = {Schnitzer, H. J.},
  title   = {Spin structure in meson spectroscopy with an effective scalar confinement of quarks},
  journal = {Phys. Rev. Lett.},
  volume  = {35},
  pages   = {1540},
  year    = {1975}
}

@article{Bali:2000un,
  author  = {Bali, G. S.},
  title   = {Casimir scaling of {SU(3)} static potentials},
  journal = {Phys. Rev. D},
  volume  = {62},
  pages   = {114503},
  year    = {2000},
  eprint  = {hep-lat/0006022},
  archivePrefix = {arXiv}
}

@article{Hiyama:2003cu,
  author  = {Hiyama, E. and Kino, Y. and Kamimura, M.},
  title   = {Gaussian expansion method for few-body systems},
  journal = {Prog. Part. Nucl. Phys.},
  volume  = {51},
  pages   = {223},
  year    = {2003}
}

@book{Boudreau:2018acp,
  author    = {Boudreau, J. F. and Swanson, E. S.},
  title     = {Applied Computational Physics},
  publisher = {Oxford University Press},
  address   = {Oxford},
  year      = {2018},
  note      = {Chapter 21}
}

@article{Swanson:1992ec,
    author = "Swanson, Eric S.",
    title = "{Intermeson potentials from the constituent quark model}",
    reportNumber = "MIT-CTP-2047",
    doi = "10.1016/0003-4916(92)90327-I",
    journal = "Annals Phys.",
    volume = "220",
    pages = "73--133",
    year = "1992"
}

@article{Swanson:2023prd,
    author = "Swanson, E. S.",
    journal = "Phys. Rev. D",
    volume = "107",
    pages = "074028",
    year = "2023"
}

@article{Cornwall:1981zr,
    author = "Cornwall, John M.",
    title = "{Dynamical Mass Generation in Continuum QCD}",
    journal = "Phys. Rev. D",
    volume = "26",
    pages = "1453",
    year = "1982"
}

@article{Godfrey:1985xj,
    author = "Godfrey, S. and Isgur, Nathan",
    title = "{Mesons in a Relativized Quark Model with Chromodynamics}",
    journal = "Phys. Rev. D",
    volume = "32",
    pages = "189",
    year = "1985"
}

@article{Brambilla:2003nt,
  author  = {Brambilla, N. and Gromes, D. and Vairo, A.},
  title   = {Poincar\'e invariance constraints on {NRQCD} and potential {NRQCD}},
  journal = {Phys. Lett. B},
  volume  = {576},
  pages   = {314},
  year    = {2003},
  eprint  = {hep-ph/0306107},
  archivePrefix = {arXiv}
}

@article{Capstick:1986ter,
    author = "Capstick, Simon and Isgur, Nathan",
    title = "{Baryons in a relativized quark model with chromodynamics}",
    journal = "Phys. Rev. D",
    volume = "34",
    pages = "2809",
    year = "1986",
    doi = "10.1103/PhysRevD.34.2809"
}

@article{Herbst:1976ia,
    author = "Herbst, Ira W.",
    title = "{Spectral theory of the operator $(p^2+m^2)^{1/2}-Ze^2/r$}",
    journal = "Commun. Math. Phys.",
    volume = "53",
    pages = "285--294",
    year = "1977",
    doi = "10.1007/BF01609852"
}

\end{document}